\documentclass[a4paper,prl, superscriptaddress, twocolumn,longbibliography]{revtex4-2}

\usepackage{microtype}  
\usepackage{silence}
\usepackage[utf8]{inputenc}
\usepackage[english]{babel}
\usepackage[pdftex,dvipsnames]{xcolor}     
\usepackage{graphicx}
\usepackage{amsmath,amssymb}
\usepackage{amsfonts}
\usepackage{mathtools}
\usepackage{braket}
\usepackage[T1]{fontenc}
\usepackage{lmodern}

\usepackage{titlesec}
\titleformat*{\section}{\raggedright\bfseries\sffamily\large}
\titleformat*{\subsection}{\raggedright\bfseries\sffamily}
\titleformat*{\subsubsection}{\raggedright\bfseries\sffamily}

\makeatletter
\renewcommand{\fnum@figure}{\textbf{Fig.~\thefigure}}
\makeatother
\usepackage{caption}
\usepackage{bm}

\renewcommand{\Im}{\text{Im}}
\renewcommand{\Re}{\text{Re}}
\usepackage{hyperref}
\hypersetup{colorlinks,citecolor={blue},linkcolor={red},urlcolor={red}}

\renewcommand{\eqref}[1]{(\ref{#1})}
\usepackage{empheq}

\newcommand{\PRLsep}{\noindent\makebox[\linewidth]{\resizebox{0.3333\linewidth}{1pt}{$\bullet$}}\bigskip}

\begin{document}

\title{\sffamily\Large Page-Wootters mechanism in spontaneous free-electron-photon interactions}

\date{\today}

\author{Tom Fraysse}
\affiliation{CEMES, University of Toulouse and CNRS, 31055 Toulouse, France}

\author{Adrien Teurtrie}
\affiliation{CEMES, University of Toulouse and CNRS, 31055 Toulouse, France}

\author{Axel Lubk}
\affiliation{Leibniz Institute for Solid State and Materials Research Dresden, Helmholtzstraße 20, 01069 Dresden, Germany}
\affiliation{Institute of Solid State and Materials Physics, Technische Universität Dresden, 01069 Dresden, Germany}

\author{Mathieu Kociak}
\affiliation{Laboratoire de Physique des Solides, Université Paris-Saclay and CNRS, 91405 Orsay, France}

\author{Florent Houdellier}
\affiliation{CEMES, University of Toulouse and CNRS, 31055 Toulouse, France}

\author{Hugo Lourenço-Martins}\email[]{hugo.lourenco-martins@cnrs.fr}
\affiliation{CEMES, University of Toulouse and CNRS, 31055 Toulouse, France}

\begin{abstract}
Spontaneous electron-photon interactions in electron microscopy provide an internal clock for light via the Page-Wootters mechanism. Despite the global state being stationary, the electron position and the photonic phase evolve relationally, as visualized in phase space. We harness the resulting dynamics to engineer Kerr and cross-Kerr nonlinearities in cavities, without the need for an external clock provided by a laser.
\end{abstract}

\maketitle

\section{Introduction}

Non-relativistic quantum mechanics treats space and time on different footings: spatial coordinates are associated with operators, such as the position operator $\hat{x}$, whereas time is an external scalar parameter $t$. This leads to conundrums when considering situations in which time itself acquires a quantum character, such as the definition of the arrival time of a quantum particle \cite{roncallo_when_2023,goldstein_arrival_2024}, the superposition of proper times \cite{smith_quantum_2020-1,giacomini_spacetime_2021}, or event localization in gravitational fields \cite{castro-ruiz_quantum_2020-1}. The strongest difficulties emerge in the context of quantum cosmology, where the timeless Wheeler-DeWitt equation \cite{dewitt_quantum_1967} predicts a static universe in stark contradiction with our everyday experience, a paradox usually known as ``the problem of time'' \cite{anderson_problem_2012}.

One possible way to resolve this problem is to give up time as an \emph{ab initio} external property of a system and view it as emerging from correlations between subsystems constituting it \cite{rovelli_forget_2011}. Such a concept of relational time \cite{hohn_trinity_2021-1,hohn_equivalence_2021} was put forward by D.~Page and W.~Wootters (PaW) in 1983 \cite{page_evolution_1983}. More precisely, the PaW mechanism considers a composite system $\mathcal{S}$, governed by a Hamiltonian $\hat{H}$, whose global state $\ket{\Psi}$ is an eigenstate of the total Hamiltonian, typically with vanishing eigenvalue, $\hat{H}\ket{\Psi}=0$ \cite{giovannetti_quantum_2015}. Despite being globally static, $\mathcal{S}$ can exhibit nontrivial internal dynamics at the subsystem level. To see how, $\mathcal{S}$ is partitioned into two subsystems: a clock $C$ and a system of interest $\Gamma$. The evolution of $\Gamma$ is then described relative to the states of the clock $C$, effectively turning correlations between the two subsystems into a notion of time \cite{wootters_time_1984}. Three conditions are essential to the PaW mechanism: $C$ and $\Gamma$ must be (i) entangled, (ii) noninteracting, and (iii) in a joint eigenstate of the total Hamiltonian \cite{giovannetti_quantum_2015} (with an eigenvalue that can be set to zero without loss of generality). In this framework, time is no longer an external parameter imposed on the system, but an emerging operational quantity \cite{smith_quantizing_2019-1,altaie_time_2022-1}, i.e., the state of the quantum clock $C$ \cite{chataignier_relational_2026}.

The PaW mechanism thus offers answers to some of the above-mentioned difficulties, e.g., enabling the construction of a cosmological time \cite{favalli_time_2020} or a quantum time-of-arrival operator \cite{maccone_quantum_2020}. However, it also raises conceptual questions regarding clock ambiguity and the equivalence of descriptions based on different clock choices \cite{albrecht_clock_2008,marletto_evolution_2017-1}. Experimental implementations of the PaW mechanism are therefore crucial, both to investigate these ambiguities and to exploit relational time for experimental tests in foundations of physics \cite{baumann_generalized_2021,ayatollah_rafsanjani_non-local_2024}.

In this regard, several elegant optical implementations of the PaW mechanism have been demonstrated over the past decade, exploiting entanglement between photonic degrees of freedom, including polarization \cite{moreva_time_2014,moreva_quantum_2017} and transverse modes \cite{pabon_parallel--time_2019}, to test fundamental properties such as macrorealism through the Leggett--Garg inequality \cite{moreva_quantum_2017}.

Pursuing this idea, this article bridges the gap between the experimental study of the PaW mechanism and electron microscopy. We show that the PaW mechanism is intrinsically embedded in the inelastic electron--light scattering (IELS) routinely observed in electron spectroscopy experiments.
Combined with recent advances in the manipulation and detection of single free electrons and photons \cite{garcia_de_abajo_roadmap_2025}, this connection opens up a new experimental playground to investigate foundational questions surrounding relational time.
In particular, we propose two realistic applications of the PaW mechanism in electron microscopy: the generation of effective Kerr and cross-Kerr nonlinearities in photonic cavities.
All simulations shown in this paper were performed with a home-built Python toolbox, \texttt{PyIELS}, based on the \texttt{QuTiP} library \cite{lambert_qutip_2026}, which can be downloaded from \href{https://github.com/HuLoMa/pyIELS}{GitHub}.\\

\section{Electron-photon entanglement in phase-space}

Electron microscopes employ beams of electrons traveling along an optical axis $z$ at speeds $v_0\sim 0.3$-$0.6c$ where $c$ is the speed of light in vacuum and $p_0$ the electron longitudinal momentum.  Since their transverse momentum $p_\perp$ is usually much smaller, $p_\perp < 10^{-2}p_0$, the transverse electron wavefunction can typically be factorized out and treated separately \cite{lourenco-martins_optical_2021,bourgeois_optical_2023}. We hereafter consider a situation where a single-mode optical cavity of frequency $\omega$ is inserted in the electron trajectory. This cavity can represent, e.g., a phononic \cite{li_three-dimensional_2021} or plasmonic \cite{simon_aluminum_2022} nanostructure, as well as a photonic resonator \cite{feist_cavity-mediated_2022,bezard_high-efficiency_2024}. During its transit in the optical near field, and depending on the electron--photon coupling amplitude $g_0$, the electron might exchange a few photons with this field and therefore be accelerated or decelerated. Assuming a linear approximation for the electron dispersion relation $p(E_0+\Delta E)\approx p_0+\Delta E/v_0$, where $E_0$ is the initial electron energy and $\Delta E$ a small energy variation, the interaction leaves the electron in a superposition of shifted states $\ket{p_n}=\ket{p_0+n\hbar\omega/v_0}$ with $n\in\mathbb{Z}$ \cite{feist_quantum_2015}. Since the interaction is localized in space and time, it is generally described by an $S$ matrix \cite{giulio_probing_2019,kfir_entanglements_2019}:
\begin{equation}
    \hat{S} = \exp\bigl(g_0\hat{b}\hat{a}^\dagger-g_0^*\hat{b}^\dagger\hat{a}\bigr)
    \label{EQ:QuantumPINEM_S}
\end{equation}

\noindent where $\hat{a}, \hat{a}^\dagger$ are the cavity annihilation and creation operators, $[\hat{a},\hat{a}^\dagger]=1$, and $\hat{b},\hat{b}^\dagger$ represent the shift operators enabling transitions between different electron quasi-momentum states, $(\hat{b}^\dagger)^n\ket{p_0}=\ket{p_n}$. The $S$ matrix connects the initial $\hat{\rho}_i$ and final $\hat{\rho}_f$ asymptotic states via $\hat{\rho}_f=\hat{S}\hat{\rho}_i\hat{S}^\dagger$, where $\hat{\rho}$ denotes the density operator.

In this work, we consider an initial pure state $\ket{\psi_i}=\ket{p_0}\otimes\ket{0}$, where $\ket{0}$ denotes the cavity vacuum state---a situation corresponding to the so-called electron energy-loss (EEL) regime \cite{liebtrau_spontaneous_2021}. More complex initial states are investigated in a companion paper \cite{fraysse_free_2026}, which we invite the reader to consult for a broader picture of our work.\\

\noindent Thus, in our case, the electron undergoes a sequence of spontaneous photon emissions during its transit, leaving the final electron--photon asymptotic state as \cite{kfir_entanglements_2019}:
\begin{equation}\label{eq : entanglement energy-momentum}
    \ket{\psi_f} = \hat{S}\ket{\psi_i} = \sum_{n=0}^{+\infty}\mathcal{C}_n\ket{p_{-n}}\otimes\ket{n}
\end{equation}

\noindent with $\mathcal{C}_n = e^{-\frac{|g_0|^2}{2}}g_0^n/\sqrt{n!}$ and $\ket{n}$ the photon-number states. Since the argument of $g_0$ would only add a phase shift to the main results of this paper, $g_0$ is taken to be real throughout. This state is already in Schmidt form, signaling the entanglement between the electron momentum and the cavity photon-number degrees of freedom, as recently demonstrated experimentally \cite{henke_observation_2026,preimesberger_experimental_2026}. Equation \eqref{eq : entanglement energy-momentum} represents a stationary state and already hints that the electron and photon will respectively form the clock $C$ and the system of interest $\Gamma$ (or vice versa) \cite{page_evolution_1983,foti_time_2021}. Moreover, this electron-photon state satisfies the three conditions for the PaW mechanism, i.e., it is (i) entangled, (ii) noninteracting (after the interaction region and time), and (iii) an eigenstate of the total Hamiltonian.

However, in order to observe the PaW mechanism, one must access different degrees of freedom, namely the position of the electron along the optical axis $z$ and the phase of the optical field.\\

\begin{figure}
    \centering
    \includegraphics[width=0.9\columnwidth]{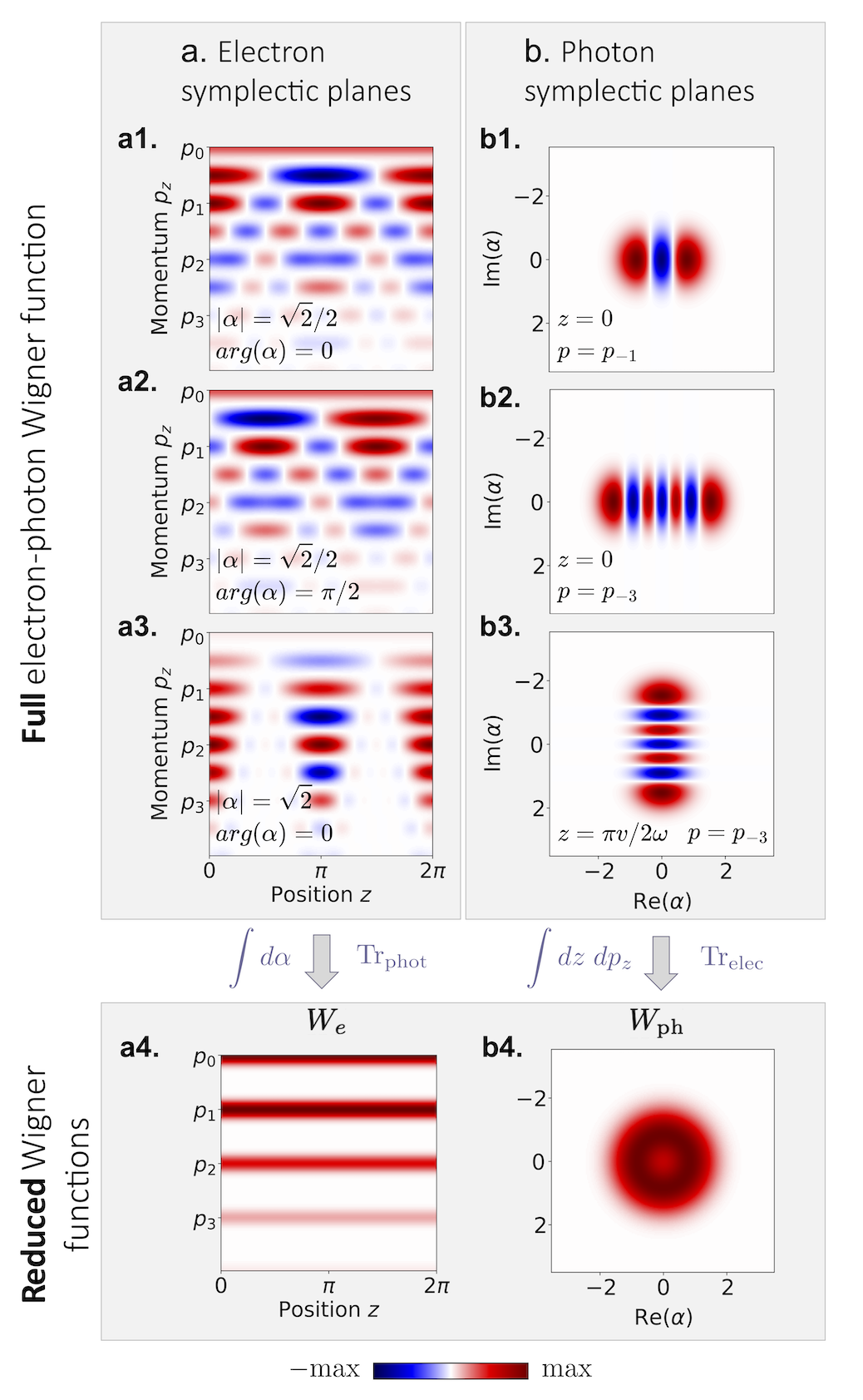}
    \caption{\textbf{Electron--photon WF for the EEL state} with $g_0=1$ shown in 2D subspaces. \textbf{(a1--a3)} $z$--$p_z$ subspace evaluated at different values of $\Im(\alpha)$ and $\Re(\alpha)$, as shown in the insets. \textbf{(b1--b3)} $\Im(\alpha)$--$\Re(\alpha)$ subspace evaluated at different values of $z$ and $p_z$, as shown in the insets. \textbf{(a4)} and \textbf{(b4)} are, respectively, the WFs of the traced electronic and photonic subsystems. The plots are normalized for readability.}
    \label{fig : entanglement in phase space}
\end{figure}

Here, the main difficulty is that the optical phase operator is ill-defined \cite{susskind_quantum_1964,carruthers_phase_1968,pegg_phase_1989,barnett_hermitian_1989}. To circumvent this difficulty, a common strategy is to switch to a phase-space representation via the Wigner function (WF) \cite{schleich_quantum_2015}. Yet, since the PaW mechanism arises directly from entanglement, unlike in previous works \cite{feist_quantum_2015,lubk_phase-space_2015-1,zhang_spontaneous_2024} which considered only the reduced electron and photon subsystems, the Wigner-Weyl transform \cite{schleich_quantum_2015} must be applied to the full electron-photon state \cite{liu_quantum_2026}:
\begin{equation}\label{eq : WW electron-photon}
        \begin{split}
        \mathcal{W}(X,P,z,p)&=\frac{1}{4\pi^2\hbar}\int_{\mathbb{R}^2}d\epsilon d\mathcal{E} \; e^{-\frac{i}{\hbar}p\epsilon}e^{-i\mathcal{E} P}\\
        &\bra{z+\epsilon/2,X+\mathcal{E}/2}\hat{\rho}_f\ket{z-\epsilon/2,X-\mathcal{E}/2}
        \end{split}
\end{equation}

\noindent where $X$ and $P$ are the photon quadratures. Throughout this work, we refer to this full four-dimensional electron–photon distribution simply as the Wigner function (WF). Subscripts attached to the Wigner function denote phase-space coordinates held fixed, whereas omitted coordinates are understood to have been integrated out.

By applying transform \eqref{eq : WW electron-photon} to the final state \eqref{eq : entanglement energy-momentum}, we obtain the EEL  WF (see Supplementary Material, SM A, for a detailed derivation):
\begin{equation}\label{eq : Wigner function EP EELS}
\begin{split}
    \mathcal{W}(X,P,z,p_\nu)=&\sum_{m=0}^{2\nu}\mathcal{C}_{-m}\mathcal{C}_{m-2\nu}^{*}W_{\ket{-m}\bra{m-2\nu}}(X,P)\\
    &\times e^{\frac{i}{\hbar}z(p_{m}-p_{2\nu-m})}
\end{split}
\end{equation}

\noindent where $\nu \in \mathbb{N}/2$ is a positive half-integer and $W_{\ket{n}\bra{m}}$ the Moyal function \cite{schleich_quantum_2015} i.e. the Wigner-Weyl transform of the photon coherence operator $\ket{n}\bra{m}$. 
For non-integer values of $\nu$, the WF evaluated at $p_\nu$ must be interpreted as a pure coherence component.  This WF is defined over a four-dimensional phase-space $(X,P,z,p)$ and therefore cannot be simply represented. 
For this reason, we have plotted sections of the WF in electron symplectic planes $\mathcal{W}_{X,P}(z,p)$ (Fig.~\ref{fig : entanglement in phase space}(a1-a3)) and in photon symplectic planes $\mathcal{W}_{z,p_\nu}(X,P)$ (Fig.~\ref{fig : entanglement in phase space}(b1-b3)), where the subscripts indicate fixed values. 
In Fig.~\ref{fig : entanglement in phase space}, the photonic complex plane is parametrized by $\alpha = (X+iP)/\sqrt{2}$ while the electron position $z$ is expressed in units of the characteristic length $v_0/\omega$. 
Because of their evocative shape and fundamental importance to the remainder of this work, we will refer to the functions $\mathcal{W}_{z,p_\nu}(X,P)$ as the caterpillar Wigner functions (CWFs). 

Remarkably, despite the state \eqref{eq : entanglement energy-momentum} being stationary, we observe that the full WF clearly contains phase information: the CWFs $\mathcal{W}_{z,p_\nu}(X,P)$ oscillate with the electron position (see Fig.~\ref{fig : entanglement in phase space}(b2--b3)), while the electron slices $\mathcal{W}_{X,P}(z,p)$ shift along $z$ with the optical phase $\arg(\alpha)=\varphi$.
This information points toward a correlation between the electron position $z$ and the optical phase $\varphi$.

On the other hand, in Fig.~\ref{fig : entanglement in phase space}(a4,b4), we show the photonic WF $W_{\text{ph}}(X,P)=\sum_\nu \int dz\, \mathcal{W}(X,P,z,p_\nu)$ and the electronic WF $W_{\text{e}}(z,p_\nu)=\int dX\, \int dP\, \mathcal{W}(X,P,z,p_\nu)$, obtained by tracing out the electron (photon) degrees of freedom.
We observe that $W_{\text{ph}}(X,P)$ and $W_{\text{e}}(z,p_\nu)$ are, respectively, invariant under rotations around the origin and translations along the $z$ axis, indicating a clear absence of phase information \cite{fraysse_free_2026}.
Moreover, the traced WFs do not display any negativity, suggesting a lack of quantum coherence \cite{kenfack_negativity_2004,spekkens_negativity_2008}. The loss of phase information and quantum coherence upon tracing is a hallmark of decoherence and a consequence of photon--electron entanglement \cite{zhang_spontaneous_2024}, here encoded in phase space \cite{liu_quantum_2026}.\\

\section{Visualization of the Page-Wootters mechanism in phase space}

\begin{figure}
    \centering
    \includegraphics[width=1.0\columnwidth]{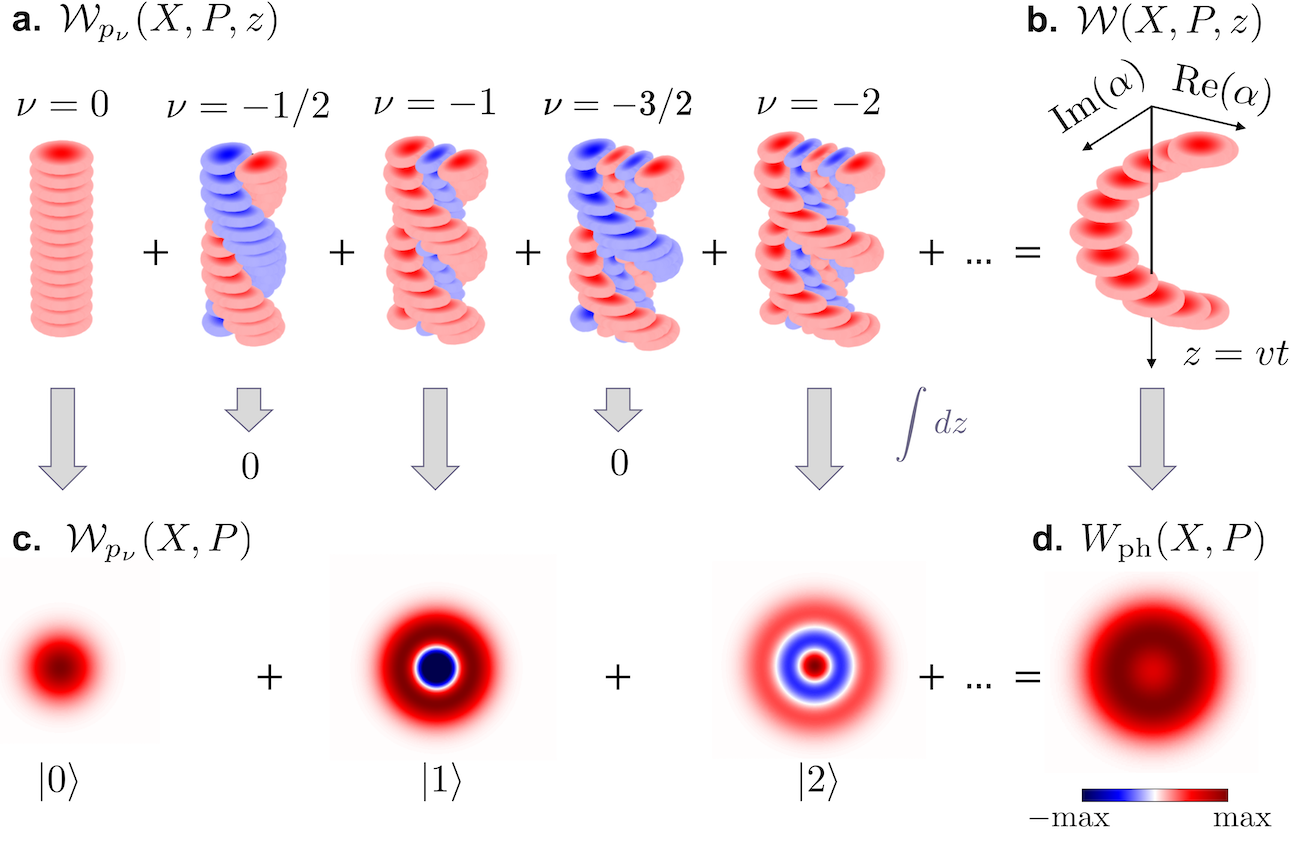}
    \caption{\textbf{(a.)} Electron-photon WF $\mathcal{W}_{p_\nu}(X,P,z)$ evaluated at specific values of electron momentum coordinates $p_\nu$. \textbf{(b.)} Summing the contribution of all these $\mathcal{W}_{p_\nu}(X,P,z)$ yields the momentum-integrated WF $\mathcal{W}(X,P,z)$. \textbf{(c.)} Integrating the momentum-evaluated WF (a) along $z$ gives electron-momentum-conditioned WF matching the WF of pure photon number states. \textbf{(d.)} Summing the different contribution of (c) or integrated (b) over $z$ both yields the photon WF $W_\text{ph}(X,P)$.}
    \label{fig : correlations in phase-space}
\end{figure}

In order to confirm the $\varphi-z$ correlations embedded in the WF, we plotted on Fig.~\ref{fig : correlations in phase-space}(a) electron-photon hyperplanes i.e. WF evaluated at specific values of electron momentum $\mathcal{W}_{p_\nu}(X,P,z)$. The latter can be seen as the above-introduced CWFs (Fig.~\ref{fig : entanglement in phase space}(b1-b3)) as a function of the electron position $z$. As already hinted on Fig.~\ref{fig : entanglement in phase space}(b1-b3), the CWFs exhibit an oscillatory behavior with a period increasing with $\vert \nu \vert$. Integrating the different CWFs along $z$ yields the electron-momentum-conditioned WFs $\mathcal{W}_{p_\nu}(X,P)$. The latter exactly match photon number states for $\nu\in\mathbb{N}$ (Fig.~\ref{fig : correlations in phase-space}(c)) and vanish otherwise, indicating that the photon state heralded by the electron momentum is a pure Fock state, as experimentally demonstrated recently \cite{arend_electrons_2025}.\\

Summing the different CWFs gives the momentum-integrated WF $\mathcal{W}(X,P,z)=\sum_\nu\mathcal{W}_{p_\nu}(X,P,z)$ (see Fig.~\ref{fig : correlations in phase-space}(b)) which can be understood as the photonic WF conditioned by the electron position. Remarkably, it exactly corresponds to an oscillating coherent state - i.e. a state with a well-defined phase - where the electron position $z$ plays the role of a time parameter. This result provides a direct phase-space visualization of the PaW mechanism \cite{foti_time_2021} and thus constitutes the central result of this section: although the global electron-photon state is stationary, the entanglement between both sub-systems gives rise to two correlated, quasi-classical dynamics. In this picture, the electron position $z$ and the optical phase $\varphi$ evolve relationally with respect to one another, with each sub-system providing a temporal reference for the other. 
The quasi-classical nature of these two emergent dynamics (electron propagation and coherent light) is particularly significant in the context of the quantum mereology program \cite{carroll_quantum_2021}, which investigates how subsystem decompositions can give rise to quasi-classical dynamics from an underlying quantum description.

\section{Linear relational dynamics}

This interpretation can be further substantiated by an alternative representation of the electron-photon final state \eqref{eq : entanglement energy-momentum} (see the detailed derivation in SM B):
\begin{equation}\label{eq : phase - position entangled state}
    \ket{\psi_f} = \frac{1}{\sqrt{2\pi\hbar}}\int_\mathbb{R} dze^{\frac{i}{\hbar}p_0z}\ket{z}\otimes\ket{\alpha(z)}
\end{equation}

\noindent with $\alpha(z) = g_0e^{-i\frac{\omega z}{v_0}}$. While Fig.~\ref{fig : correlations in phase-space}(b) indicated correlations between $z$ and $\alpha$, this equation demonstrates that, in fact, the position eigenstates of the electron are entangled to coherent states, for which the phase is proportional to $z$. We can therefore define a time operator for an observer internal to the stationary state $\ket{\psi_f}$ as $\hat{t} = \hat{z}/v_0$. This allows us to write the state $\ket{\psi_f}$ as \cite{page_evolution_1983,foti_time_2021,giovannetti_quantum_2015}:
\begin{equation}\label{eq : PaW state linear}
    \ket{\psi_f} = \frac{v}{\sqrt{2\pi\hbar}}\int_\mathbb{R} dte^{i\Omega_0t}\ket{t}\otimes\ket{\alpha(t)}
\end{equation}
with $\hat{t}\ket{t} = t\ket{t}$, and $\Omega_0 = p_0 v_0/\hbar$. In other words, the cavity follows a Schrödinger equation (see SM B):
\begin{equation}\label{EQ:Schrodinger_linear}
        i\hbar\frac{\partial}{\partial z}\ket{\alpha(z)} = \hat{H}^\text{(1)}_{z}\ket{\alpha(z)}
\end{equation}

\noindent with $\hat{H}^\text{(1)}_{z}=\hbar\frac{\omega}{v_0}\hat{N}$, $\hat{N}=\hat{a}^\dagger\hat{a}$ and the superscript $(1)$ highlights the linear approximation. In \eqref{EQ:Schrodinger_linear}, the role of the time-parameter is played by $z$, therefore confirming that the electron sub-system acts as a clock $C$ for the photon sub-system $\Gamma$, a situation envisioned in \cite{chataignier_relational_2026}.\\

\noindent The latter is an important result of this article. Indeed, while previous works have shown that phase information can be transferred through spontaneous IELS \cite{kfir_optical_2021,zhu_programming_2026}, most phase-sensitive techniques developed in the context of ultrafast electron microscopy rely on an external temporal reference imposed by a pulsed laser. This external clock has enabled the preparation of shaped free-electron states \cite{di_giulio_free-electron_2020}, the generation and control of non-classical cavity states \cite{zhu_programming_2026,zheng_elastic_2026,kfir_optical_2021,zhang_spontaneous_2024}, and Ramsey-type interferometry \cite{echternkamp_ramsey-type_2016,nabben_attosecond_2023,gaida_attosecond_2024}. In contrast, our works reveals that spontaneous electron-photon entanglement intrinsically provides an internal relational temporal reference, thereby enabling to envision phase-based schemes in electron microscopy without requiring an externally imposed laser, and therefore not restricted to ultrafast electron microscope but applicable to any electron microscope. We now conclude this article by proposing such applications of the PaW mechanism to electron microscopy. 

\section{Electron-position heralding of phase-controlled coherent states}

\begin{figure}
    \centering
    \includegraphics[width=1.0\columnwidth]{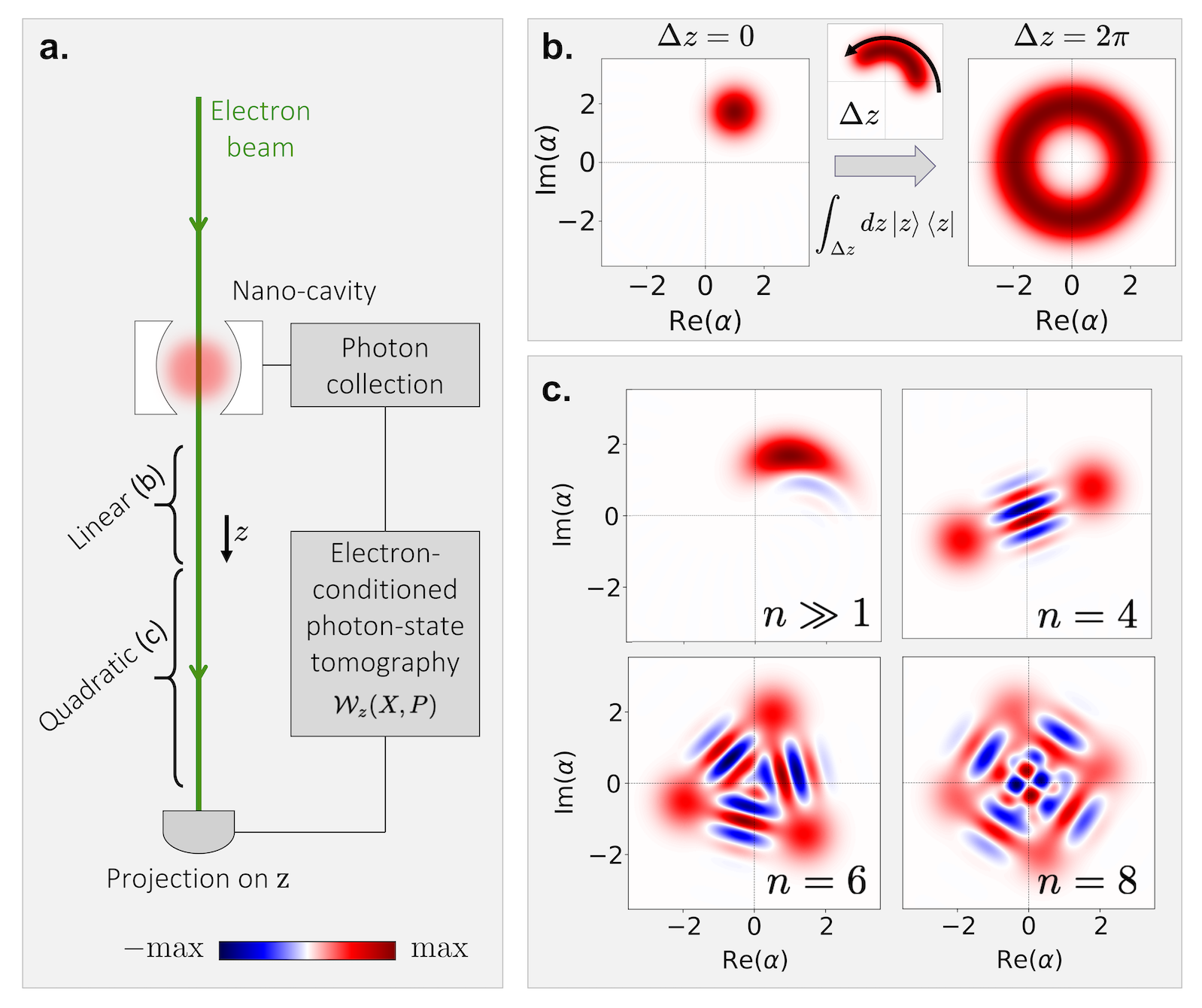}
    \caption{\textbf{(a) Schematics of the experimental setup} required to observe electron-photon position-phase correlations. In \textbf{(b)} and \textbf{(c)} we show the WF of the photonic state inside the cavity for measurement conditioned on the electron position, respectively in the short and long propagation length ranges. For better visibility, we have chosen a strong electron-light coupling $g_0=2$ and normalized the plots.}
    \label{fig : z proj}
\end{figure}

Equation \eqref{eq : PaW state linear} shows that phase information resulting from the PaW mechanism could be measured in the cavity by projecting the electron beam onto a position state $\ket{z}$. Such a procedure could be achieved using the experimental setup shown in Fig.~\ref{fig : z proj}(a) consisting of an electron-conditioned quantum state tomography of the photon state. The latter is realized by correlating the detection of single photons extracted from the cavity with the detection of single electrons on an event-based detector, as demonstrated in \cite{varkentina_cathodoluminescence_2022,arend_electrons_2025}. The electron detection consists in a spatially localized bucket detector that absorbs the electron within a finite longitudinal slice \(\Delta z\), without resolving its transverse position or detection time, therefore realizing a $z$-projection represented by the operator $P_{\Delta z}(z) = \int_{\Delta z} dz \ket{z} \bra{z}$.\\ 

As illustrated in Fig.~\ref{fig : z proj}(b), if the $z$-integration range is null $\Delta z = 0$, the cavity is heralded in a coherent state $\ket{\alpha(z)}$ with a phase $\arg(\alpha(z))=\omega z/v_0$ which can be tuned by changing the position of the projection. This case corresponds to the semi-classical limit EEL model \cite{garciia_de_abajo_multiple_2013} which predicts that a classical electron current generates a coherent state. Nevertheless, a detector with $\Delta z \neq 0$ heralds the cavity on a phase-diffused coherent state $\int_{\Delta z}dz\ket{\alpha(z)}$. In the limit where $\Delta z\geq \Delta z_\text{lim}=2\pi v_0/\omega$, all the phase information is lost and the cavity ends up in a phase-averaged coherent state i.e., a time-independent state. To estimate the order of magnitude required to obtain information, we consider an electron with velocity $v_0=0.7c$ entangled with a photon of wavelength $\lambda = 515$nm, leading to $\Delta z_\text{lim}=$360nm.

\section{Generation of a non-local Kerr-nonlinearity}

The results of the previous section only apply when the electron undergoes a free drift over a short propagation range, i.e., when the electron dispersion can be linearized. For longer propagation distances, a quadratic correction must be included i.e. $p(E_0+\Delta E) \approx p_0+\frac{\Delta E}{v_0}-\frac{\Delta E^2}{2m_e\gamma^3v_0^3}$ \cite{di_giulio_free-electron_2020}. With this correction, the electron's momentum components read $p_n = p_0+n\hbar\omega/v_0-2\pi\hbar n^2/z_T$, with $z_T$ the Talbot distance \cite{di_giulio_free-electron_2020}. Thus, in presence of this quadratic term, equation \eqref{eq : PaW state linear} becomes (see SM B):
\begin{equation}\label{eq : phase - position dispersive projection}
        \ket{\psi_f} = \frac{v}{\sqrt{2\pi\hbar}}\int_\mathbb{R} dte^{i\Omega_0t }\ket{t}\otimes\ket{\phi(t)}   
\end{equation}
\noindent with the new conditional photonic state:
\begin{equation}
    \ket{\phi(t)} = \sum_{n=0}^{+\infty}\mathcal{C}_ne^{-in\omega t}e^{-2\pi in^2\frac{vt}{z_T}}\ket{n} 
\end{equation}

\noindent where we recall that $\hat{t}=\hat{z}/v_0$.
Therefore, in the presence of the quadratic term in the electron phase, the cavity now follows the Schrödinger equation (see SM B):
\begin{equation}\label{EQ:Schrodinger_nonlinear}
        i\hbar\frac{\partial}{\partial z}\ket{\phi(z)} = \hat{H}^\text{(2)}_{z}\ket{\phi(z)}
\end{equation}

\noindent with the Kerr-type non-linear Hamiltonian \cite{stobinska_wigner_2008,kirchmair_observation_2013}:
\begin{equation}\label{EQ:Kerr_Hamiltonian}
    \hat{H}^{(2)}_{z}=\hbar\frac{\omega}{v_0}\hat{N}+\frac{2\pi\hbar}{z_T}\hat{N}^2.
\end{equation}

\noindent Hence, because of entanglement, the quadratic phase attached to each electron momentum components leads to a photon-number-dependent phase in the cavity, translating into a Kerr-like nonlinearity. In other words, this result shows that the electron can act as an effective dispersive medium for the cavity photon, extending the recent interpretation of the electron as an effective optical refractive index \cite{zheng_elastic_2026}. 
This analogy becomes particularly useful when considering the dynamics of coherent states in a Kerr medium, where the nonlinear evolution leads to the formation of fractional revival of cat states, see Fig.~\ref{fig : z proj}(c). 
Specifically, the conditional photonic state $\ket{\phi(t)}$ evolves into an $n$/2-order cat state for $t_n=z_T/(nv_0)$, for even $n$. Remarkably, we see that these Kerr-like fractional revivals of the photonic state are synchronized with the electronic Talbot revivals \cite{di_giulio_free-electron_2020}. 
This is a consequence of the fact that the quadratic phase - both responsible for the Talbot effect and the Kerr revivals - is shared between the electron momentum $\ket{p_n}$ and photon number $\ket{n}$ components.\\

\noindent This Kerr nonlinearity based on the PaW mechanism has several advantages. First, contrary to a material medium limited by a slow response time \cite{shapiro_single-photon_2006}, the electron-induced Kerr non-linearity does not. 
Second, the electron projection immediately stops the dispersive effect, thereby enabling to maintain a generated cat state as long as the cavity losses enables it. 

\section{Generation of a cross-Kerr interaction}

Finally, the interaction between the electron beam and the cavity is non-resonant \cite{konecna_entangling_2022}.
Consequently, the electron beam can easily be equally and simultaneously coupled to two modes of a multimode cavity, of respective frequencies $\omega_1$ and $\omega_2$. Remarkably, in that situation - commonly achieved in electron microscopy - the two-modes conditional photonic state reads (see SM C):
\begin{equation}
    \begin{split}
    \ket{\phi(z)} =& \sum_{n_1,n_2=0}^{+\infty}
    \mathcal{C}_{n_1}\mathcal{C}_{n_2}
    e^{-in_1\omega_1 z/v_0}e^{-in_2\omega_2 z/v_0}
    e^{-2\pi i n_1^2 z/z_{T,1}}\\
    &\times e^{-2\pi i n_2^2 z/z_{T,2}}e^{-4\pi i n_1n_2 z/z_{T,12}}
    \ket{n_1,n_2},
\end{split}
\end{equation}

\noindent with $n_1, n_2$ the photon numbers in modes 1 and 2, $z_{T,1}$ and $z_{T,2}$ the Talbot distance of the modes 1 and 2, and $z_{T, 12}=\frac{4\pi m_e\gamma^3v_0^3}{\hbar\omega_1\omega_2}$ the cross-Kerr distance. Therefore, as a consequence of the PaW mechanism, the cavity follows the Schrödinger evolution:
\begin{equation}\label{EQ:Schrodinger_crossKerr}
        i\hbar\frac{\partial}{\partial z}\ket{\phi(z)} = \hat{H}^\text{CK}_{z}\ket{\phi(z)}
\end{equation} 

\noindent with the effective Hamiltonian
\begin{equation}
    \hat{H}_{z}^\text{CK}
    = \hat{H}^{(2)}_{z,1}+\hat{H}^{(2)}_{z,2}+\frac{4\pi\hbar}{z_{T,12}}\hat{N}_1\hat{N}_2
\end{equation}
\noindent with $\hat{H}^{(2)}_{z,1}$ and $\hat{H}^{(2)}_{z,1}$ the Kerr Hamiltonian of each mode, as defined in \eqref{EQ:Kerr_Hamiltonian}.
The last term corresponds to a so called cross-Kerr interaction \cite{holland_single-photon-resolved_2015,combes_two-photon_2018,kounalakis_tuneable_2018} and translates a non-linear interaction between the two cavity modes mediated by the electron.

\section{Conclusion}

In summary, the PaW mechanism plays a central role in IELS, which allows us to harness it for applications in electron microscopy or, conversely, to envision electron microscopes as versatile testbeds for foundational experiments related to the concept of quantum time. While photon-based experiments have played, and continue to play, a pivotal role in this context \cite{moreva_time_2014,moreva_quantum_2017,pabon_parallel--time_2019}, the hybrid electron-photon system discussed in this paper offers several unique features. First, the two subsystems are physically spatially separated, which makes it possible to address potential loopholes related to locality. Second, thanks to their non-zero rest mass, swift electrons are privileged candidates for quantum reference frames based schemes \cite{giacomini_quantum_2019-1,giacomini_spacetime_2021,hausmann_measurement_2025}, while their high velocities make them particularly suited to investigating scenarios involving relativistic time dilation \cite{paige_classical_2020,smith_quantum_2020-1}. 
Finally, building on recent developments in the generation and control of multi-electron beams \cite{haindl_femtosecond_2025}, our work could be extended to scenarios in which two electrons share a common quantum clock, thereby opening the way to tests of effects related to the relativity of simultaneity.

\PRLsep
\begin{acknowledgments}
During the preparation of this manuscript, we became aware of an independent work addressing a similar research question concerning the Kerr nonlinearity induced by the electron dispersion \cite{alessandrini_deterministic_2026}. This study has been supported through the grant NanoX n° ANR-17-EURE-0009 in the framework of the "Programme des Investissements d’Avenir" and by the European Union under grant agreement no. 101094299 (IMPRESS). This work was partly funded by the European Union (ERC Advanced Grant FreeQCC, Grant Agreement No. 101201156).
\end{acknowledgments}

\bibliographystyle{unsrt}
\bibliography{PaW_IELS.bib}

\newpage
\appendix
\onecolumngrid
\begin{center}
    \sffamily\Large\bfseries Supplementary Material
\end{center}

\section{A - Electron-photon Wigner function} \label{SI : A}

\noindent
We shall give the expression of the Moyal functions.
For the electron we have:
\begin{eqnarray}\label{eq:moyal electron}
        W_{\ket{p_k}\bra{p_{k'}}}(z,p)&=&\frac{1}{2\pi\hbar}\int_{-\infty}^{+\infty}d\epsilon\braket{z+\epsilon/2|p_k}\braket{p_{k'}|z-\epsilon/2}e^{-\frac{i}{\hbar}p\epsilon}\\
        &=&\frac{1}{2\pi\hbar}e^{\frac{i}{\hbar}z(p_k-p_{k'})}\delta\left(p-\frac{p_k+p_{k'}}{2} \right)
\end{eqnarray}
Then the photonic Moyal function is given by:
\begin{equation}\label{eq:moyal photon}
    \begin{gathered}
        W_{\ket{n}\bra{n'}}(X,P)=\frac{1}{2\pi}\int_{-\infty}^{+\infty}d\mathcal{E}\braket{X+\mathcal{E}/2|n}\braket{n'|X-\mathcal{E}/2}e^{-iP\mathcal{E}}
    \end{gathered}
\end{equation}
We shall take the result from  \cite{schleich_quantum_2015}, thus for $n'>n$:
\begin{equation}
    W_{\ket{n}\bra{n'}}(X,P)=2\frac{(-1)^n}{\pi}\sqrt{\frac{n!}{n'!}}(2(X-iP))^{n'-n}e^{-2(X^2+P^2)}L_n^{n'-n}(4(X^2+P^2))
\end{equation}
with $L_n^{n'-n}$ the generalized Laguerre polynomials.
For $n>n'$:
\begin{equation}
    W_{\ket{n}\bra{n'}}(X,P)=2\frac{(-1)^{n'}}{\pi}\sqrt{\frac{n'!}{n!}}(2(X+iP)^*)^{n-n'}e^{-2(X^2+P^2)}L_{n'}^{n-n'}(4(X^2+P^2))
\end{equation}
Let's apply the transformation defined in \eqref{eq : WW electron-photon} to the EELS density matrix, which is given by:
\begin{equation}\label{eq : rho EELS for EP WF}
    \hat{\rho}_f=\sum_{n,n'=0}^{+\infty}\mathcal{C}_n\mathcal{C}_{n'}^{*}\ket{p_{-n},n}\bra{p_{-n'},n'}   
\end{equation}
with $\mathcal{C}_n=e^{-\frac{|g_0|^2}{2}}g_0^n/\sqrt{n!}$.
Then, we apply the Wigner-Weyl transform the $\hat{\rho}_f$:
\begin{equation}
        \mathcal{W}(X,P,z,p)=\sum_{n,n'=0}^{+\infty}\mathcal{C}_n\mathcal{C}_{n'}^{*}W^{\text{ph}}_{\ket{n}\bra{n'}}(X,P)W^{\text{e}}_{\ket{p_{-n}}\bra{p_{-n'}}}(z,p)
\end{equation}
Now we replace the electronic Moyal function $W^{\text{e}}_{\ket{p_{-n}}\bra{p_{-n'}}}$ by its expression given by equation \eqref{eq:moyal electron}:
\begin{equation}\label{eq : inter WF EELS electron photon}
        \mathcal{W}(X,P,z,p)=\sum_{n,n'=0}^{+\infty}\mathcal{C}_n\mathcal{C}_{n'}^{*}W^{\text{ph}}_{\ket{n}\bra{n'}}(X,P)e^{\frac{i}{\hbar}z(p_{-n}-p_{-n'})}\delta\left(p-\frac{p_{-n}+p_{-n'}}{2}\right)
\end{equation}
Thus, the non-zero terms of the above sum are the one which verify $2p=p_{-n}+p_{-n'}$.
For convenience, we set $p=p_\nu=p_0+\nu\hbar\omega/v_0$, $\nu\in\mathbb{R}$.
Therefore, $\nu$ has to verify:
\begin{equation}\label{eq:condition on nu}
    \nu=-\frac{n+n'}{2}
\end{equation}
The variable $\nu$ can be either a negative integer or half-integer, otherwise all the other terms are zero.
Using the above condition we can replace $n'$ by $-2\nu-n$ to simplify expression \eqref{eq : inter WF EELS electron photon}.
Then the electron-photon Wigner function reduces to: 
\begin{equation}\label{Aeq : Wigner function EP EELS}
    \mathcal{W}(X,P,z,p_\nu)=\sum_{n=0}^{-2\nu}\mathcal{C}_n\mathcal{C}_{-2\nu-n}^{*}W_{\ket{n}\bra{-2\nu-n}}(X,P)e^{\frac{i}{\hbar}z(p_{-n}-p_{2\nu+n})}
\end{equation}

\section{B - Page-Wootters mechanism}

\noindent We start we the electron-photon state resulting from EELS interaction:
\begin{equation}\label{Aeq : entanglement energy-momentum}
    \ket{\psi_f} = \hat{S}\ket{\psi_i} = \sum_{n=0}^{+\infty}\mathcal{C}_n\ket{p_{-n}}\otimes\ket{n}
\end{equation}
Using the identity $\int dz\ket{z}\bra{z} = \hat{\text{I}}\text{d}$:
\begin{equation}
    \ket{\psi_f} =  \sum_{n=0}^{+\infty}\int_{\mathbb{R}}dz \; \mathcal{C}_n\braket{z|p_{-n}}\ket{z}\otimes\ket{n}
\end{equation}
We have $\braket{z|p_{-n}} = e^{\frac{i}{\hbar}p_{-n}z}/\sqrt{2\pi\hbar}$, thus:
\begin{equation}
    \ket{\psi_f} =  \frac{1}{\sqrt{2\pi\hbar}}\int_{\mathbb{R}}dz\ket{z}\otimes\sum_{n=0}^{+\infty}\mathcal{C}_ne^{\frac{i}{\hbar}p_{-n}z}\ket{n}
\end{equation} 
Then, using linear approximation for the momentum $p_{-n}$ we get:
\begin{equation}
    \ket{\psi_f} = \frac{1}{\sqrt{2\pi\hbar}}\int_\mathbb{R} dze^{\frac{i}{\hbar}p_0z}\ket{z}\otimes\ket{\alpha(z)}
\end{equation}
with $\alpha(z) = g_0e^{-i\frac{\omega z}{v_0}}$, with $v_0$ the initial velocity of the electron beam and $\omega$ the photon frequency.
If we add the quadratic correction:
\begin{equation}
    \begin{split}
        \ket{\psi_f} = \frac{1}{\sqrt{2\pi\hbar}}\int_\mathbb{R} dze^{\frac{i}{\hbar}p_0z }\ket{z}\otimes\ket{\phi(z)}   
    \end{split}
\end{equation}
with:
\begin{equation}
    \ket{\phi(z)} = \sum_{n=0}^{+\infty}\mathcal{C}_ne^{-in\frac{\omega z}{v_0}}e^{-2\pi in^2\frac{z}{z_T}}\ket{n} 
\end{equation}

\noindent We can now differentiate the latter with respect to $z$:
\begin{equation}
    \frac{\partial}{\partial z}\ket{\phi(z)}=\sum_{n=0}^{+\infty}\left(-i\frac{n\omega}{v}-i\frac{2\pi n^2}{z_T}\right)\mathcal{C}^0_ne^{-in\omega z/v}e^{-2\pi i n^2 z/z_T}\ket{n}.
\end{equation}

\noindent Defining the photon number operator $\hat{N}=\hat{a}^\dagger\hat{a}$ so that $\hat{N}\ket{n}=n\ket{n}$, we obtain:
\begin{equation}
    \frac{\partial}{\partial z}\ket{\phi(z)}=-i\left(\frac{\omega}{v}\hat{N}+\frac{2\pi}{z_T}\hat{N}^2 \right)\ket{\phi(z)}.
\end{equation}

\noindent Therefore, the conditional photonic state follows a Schrödinger-like equation with respect to the spatial coordinate $z$:
\begin{equation}
    i\hbar\frac{\partial}{\partial z}\ket{\phi(z)} = \hat{H}^{(2)}_{z}\ket{\phi(z)}
\end{equation}

\noindent where the effective spatial Hamiltonian reads:
\begin{equation}\label{eq : def Kerr Hamiltonian}
    \hat{H}^{(2)}_{z}
    =
    \hbar\frac{\omega}{v}\hat{N}
    +\frac{2\pi\hbar}{z_T}\hat{N}^2.
\end{equation}
The term proportional to $\hat{N}^2$ has the same mathematical form as a Kerr nonlinearity and arises from the quadratic dispersion of the electron. In absence of electron dispersion (linear approximation), the Hamiltonian and conditional photonic state reduce to:
\begin{equation}
        \hat{H}^{(1)}_{z}\approx\hbar\frac{\omega}{v}\hat{N} \quad \text{and}, \; \ket{\phi(z)} \approx \ket{\alpha(z)}
\end{equation}

\section{C - Cross-Kerr dynamics}

\noindent We consider the interaction between an electron and two optical modes associated to the frequencies $\omega_1$ and $\omega_2$. We model the interaction using two scattering matrices $\hat{S}_1$ and $\hat{S}_2$, which depend on the electron photon coupling constants $g_1$ and $g_2$, respectively. After interaction, the electron-photon state is given by:
\begin{eqnarray}
    \ket{\psi_f} &=&\hat{S}_1\hat{S}_2\ket{p_0}\otimes\ket{0,0}\\
    &=&\sum_{n_1,n_2=0}^{+\infty}
    \mathcal{C}_{n_1}\mathcal{C}_{n_2}\ket{p_{-n_1,-n_2}}\otimes\ket{n_1,n_2}
\end{eqnarray}
with $p_{-n_1,-n_2}$ the momentum of an electron having the energy $E_0-n_1\hbar\omega_1-n_2\hbar\omega_2$, and the coefficients $\mathcal{C}_{n_1}$ and $\mathcal{C}_{n_2}$ depends on $g_1$ and $g_2$, respectively.
As a reminder \cite{di_giulio_free-electron_2020}:
\begin{equation}
    p(E_0+\Delta E) \approx p_0+\frac{\Delta E}{v_0}-\frac{\Delta E^2}{2m_e\gamma^3v_0^3}
\end{equation}
Thus:
\begin{equation}
    p_{-n_1,-n_2} = p_0-n_1\hbar\omega_1/v_0-n_2\hbar\omega_2/v_0-2\pi n_1^2/z_{T,1}-2\pi n_2^2/z_{T,2}-4\pi n_1n_2/z_{T,12},
\end{equation}
with $z_{T,12}$ the cross-Kerr distance:
\begin{equation}
    z_{T,12} = \frac{4\pi m_e\gamma^3v_0^3}{\hbar\omega_1\omega_2}
\end{equation}
Using the same method as SM B, one can write $\ket{\psi_f}$ as:
\begin{equation}
    \begin{split}
        \ket{\psi_f} = \frac{1}{\sqrt{2\pi\hbar}}\int_\mathbb{R} dze^{\frac{i}{\hbar}p_0z }\ket{z}\otimes\ket{\phi(z)}   
    \end{split}
\end{equation}
with:
\begin{equation}
    \begin{split}
    \ket{\phi(z)} = \sum_{n_1,n_2=0}^{+\infty}
    \mathcal{C}_{n_1}\mathcal{C}_{n_2}
    e^{-in_1\omega_1 z/v_0}e^{-in_2\omega_2 z/v_0}
    e^{-2\pi i n_1^2 z/z_{T,1}}
    e^{-2\pi i n_2^2 z/z_{T,2}}e^{-4\pi i n_1n_2 z/z_{T,12}}
    \ket{n_1,n_2},
\end{split}
\end{equation}

\end{document}